\documentclass[prd,showpacs,superscriptaddress,floatfix,nofootinbib,10pt]{revtex4-2}
\usepackage{times}
\usepackage{amssymb,amsbsy,amsmath,amsfonts}
\usepackage{graphicx}
\usepackage{float}
\usepackage{color}
\usepackage{orcidlink}
\usepackage{morefloats}
\usepackage{rotating}
\usepackage{srcltx}
\usepackage{slashed}
\usepackage{multirow}
\usepackage{verbatim}
\usepackage{hyperref}
\usepackage{tabularx}
\usepackage{bm}
\allowdisplaybreaks[4]

\usepackage{bbding}
\usepackage{threeparttable}

\usepackage{mathrsfs}

\newcommand{\PreserveBackslash}[1]{\let\temp=\\#1\let\\=\temp}
\newcolumntype{C}[1]{>{\PreserveBackslash\centering}p{#1}}
\newcolumntype{R}[1]{>{\PreserveBackslash\raggedleft}p{#1}}
\newcolumntype{L}[1]{>{\PreserveBackslash\raggedright}p{#1}}

\newcommand{\itp}{\affiliation{Institute of Theoretical Physics, Chinese Academy of Sciences, Beijing 100190, China}}

\begin{document}

\title{\boldmath 
Final-state interaction signatures in $\psi(3770)\to K^+\Xi^0\bar{\Sigma}^-$ and $\psi(3770)\to \pi^-\Xi^0\bar{\Xi}^+$: predictions for BESIII invariant-mass spectra
} 


\author{Jing Song\orcidlink{0000-0003-3789-7504}}
\email[]{Song-Jing@buaa.edu.cn}
\affiliation{Center for Theoretical Physics, School of Physics and Optoelectronic Engineering, Hainan University, Haikou 570228, China}
\itp 
\affiliation{Departamento de Física Teórica and IFIC, Centro Mixto Universidad de Valencia-CSIC Institutos de Investigación de Paterna, 46071 Valencia, Spain}

\author{Lian-Rong Dai\orcidlink{0000-0002-8320-0651}}%
\email[]{dailianrong@huznu.edu.cn}
\affiliation{School of Science, Huzhou Normal University, Huzhou, 313000, Zhejiang, China}
\itp 


\author{Eulogio Oset\orcidlink{0000-0002-4462-7919}}%
\email[]{oset@ific.uv.es}
\affiliation{Departamento de Física Teórica and IFIC, Centro Mixto Universidad de Valencia-CSIC Institutos de Investigación de Paterna, 46071 Valencia, Spain}
\itp 
\affiliation{Department of Physics, Guangxi Normal University, Guilin 541004, China}

\begin{abstract}
We study the decays $\psi(3770)\to K^+\Xi^0\bar\Sigma^-$
and $\psi(3770)\to\pi^-\Xi^0\bar\Xi^+$ using SU(3) flavor
symmetry and the chiral unitary approach. We combine tree-level
production with meson--baryon and meson--antibaryon rescattering
to calculate all six two-body invariant-mass distributions.
The $K^+\bar\Sigma^-$ spectrum shows a near-threshold
enhancement associated with the $\Xi(1690)$. For the adopted
parameters, both pion spectra contain a weaker, broader
$\Xi(1620)$ structure and a sharp $\Xi(1690)$ peak.
The relative resonance strengths depend on the ratio of the
production coefficients.  Broad enhancements in the
baryon--antibaryon spectra follow from projections of the
same three-body amplitudes. These predictions provide
complementary tests of the $\pi\Xi$ and $\bar K\Sigma$
dynamics in future measurements at BESIII.
\end{abstract}

\maketitle

\section{Introduction}
\label{sec:intro}

The decay $\psi(3770)\to K^+\Xi^0\bar\Sigma^-$ has recently
been observed by the BESIII Collaboration~\cite{BESIII:2026oyx}.
This reaction provides a new baryon--antibaryon--pseudoscalar
channel for studying meson--baryon interactions in
vector-charmonium decays. The $K^+\Xi^0$,
$K^+\bar\Sigma^-$, and $\Xi^0\bar\Sigma^-$ invariant-mass
distributions contain information on final-state interactions
and intermediate baryon resonances. The related decay
$\psi(3770)\to\pi^-\Xi^0\bar\Xi^+$ provides $\pi^-\Xi^0$ and $\pi^-\bar\Xi^+$ channels
for examining the same strange-baryon dynamics.

The two decays involve different strangeness sectors. The
$K^+\Xi^0$ pair has Strangeness $S=-1$ and third component of isospin $I_3=1$, which fixes $I=1$.
The $K^+\bar\Sigma^-$ pair has $S=+2$ and is related by charge
conjugation to the $\bar K\Sigma$ channel.  
The spectator $\Xi^0$ has $I=1/2$. Conservation of the
total isospin $I=0$ requires the meson--antibaryon pair
to have $I=1/2$ in the isospin limit.
The meson--antibaryon amplitudes are obtained by charge conjugation of the corresponding $S=-2$ meson--baryon amplitudes.
Similarly, the $\pi^-\Xi^0$ and $\pi^-\bar\Xi^+$
interactions also contribute in $I=1/2$ in the pion decay amplitude.
The $K^+\bar\Sigma^-$ and the two pion distributions involve the
dynamics associated with the low-lying $\Xi(1620)$ and $\Xi(1690)$
resonances.

The low-lying $\Xi$ resonances have been extensively studied in the chiral unitary approach. The interaction of pseudoscalar mesons with the baryon octet follows from the chiral Lagrangian and is unitarized by solving a coupled-channel Bethe--Salpeter equation~\cite{Oset:1997it,Oset:2001cn,Li:2023olv,Garcia-Recio:2003ejq,Li:2025exm,Liu:2023jwo}. The relevant $S=-2$, $I=1/2$ channels are $\pi\Xi$, $\bar K\Lambda$, $\bar K\Sigma$, and $\eta\Xi$. A dynamically generated $J^P=1/2^-$ state associated with the $\Xi(1620)$ was obtained in Ref.~\cite{Ramos:2002xh}. Within the chiral unitary approach, the $\Xi(1690)$ was generated near the $\bar K\Sigma$ threshold in Ref.~\cite{Sekihara:2015qqa}. Calculations
with pseudoscalar and vector mesons examined the narrow width
and decay properties of the $\Xi(1690)$ in
Ref.~\cite{Khemchandani:2016ftn}. Extensions including Born terms and next-to-leading-order chiral contributions generated both states in Ref.~\cite{Feijoo:2023wua}. 

Charmed-baryon decays illustrate the role of this production mechanism. The reactions $\Xi_c\to\pi^+MB$, with $M$ and $B$ denoting a meson and a baryon, were proposed in Ref.~\cite{Miyahara:2016yyh} to study the $\pi\Xi$, $\bar K\Lambda$, and $\bar K\Sigma$ spectra. Motivated by the observation of the $\Xi(1620)^0$ and evidence for the $\Xi(1690)^0$ in $\Xi_c^+\to\Xi^-\pi^+\pi^+$~\cite{Belle:2018lws}, both structures were described with a common four-channel chiral-unitary amplitude in Ref.~\cite{Li:2023olv}. In that calculation, the $\Xi(1620)$ couples mainly to $\pi\Xi$ and $\bar K\Lambda$ channels, while the $\Xi(1690)$ couples predominantly to the $\bar K\Sigma$ channel. The weak decay generates $\bar K\Lambda$, $\bar K\Sigma$, and $\eta\Xi$, which subsequently rescatter into the observed $\pi\Xi$ final state. 
The relative channel weights
affect the strengths of the two resonance signals.

Further constraints on the $S=-2$ interaction have been
obtained from the $K^-\Lambda$ correlation function in
Ref.~\cite{Sarti:2023wlg}. The correlation-constrained
amplitude was applied to $\Xi_b^-\to J/\psi\Lambda K^-$
in Ref.~\cite{Feijoo:2024qqg}, where differences from the
measured spectrum remained near threshold.
Coupled-channel meson--baryon amplitudes provide the framework for describing dynamically generated resonances and their contributions to decay spectra. The line shapes depend on the initial production weights, the loop functions, and interference between tree-level and rescattering contributions. The nearby $\bar K\Lambda$ and $\bar K\Sigma$ thresholds play an important role in shaping the structures associated with the $\Xi(1620)$ and $\Xi(1690)$, respectively~\cite{Li:2023olv}. The connection between poles on different Riemann sheets and structures in the $\pi\Xi$ invariant-mass distribution has also been studied in Ref.~\cite{Nishibuchi:2025uvt}. A coherent combination of the tree-level contribution and the complete coupled-channel rescattering amplitude provides a common framework for comparing the resonance signals in different production reactions.

Three-body charmonium decays constitute a natural framework for studying these final-state interactions. 
The reactions
$J/\psi\to\Lambda\bar\Lambda\pi^0$~\cite{Ren:2026ila},
$J/\psi\to\Lambda\pi\bar\Sigma$~\cite{Lyu:2026ums},
$J/\psi\to\Lambda\bar\Sigma^0\eta$~\cite{Dai:2026zqn}, $J/\psi\to\Xi^0\bar\Lambda K^0$~\cite{Lyu:2026rsm}, and $\psi(3686)\to\Lambda\bar\Lambda\eta$~\cite{Ikeno:2026zpv}
were investigated within a framework based on SU(3) flavor symmetry in the production mechanism and incorporating meson--baryon rescattering.
Taking the charmonium as a light-flavor SU(3) singlet imposes SU(3) relations among the production weights of the intermediate channels.
In particular, a prominent contribution from the dynamically generated
$\Xi(1690)$ was found in the calculated
$K^0\bar\Lambda$ mass distribution in the $J/\psi\to\Xi^0\bar\Lambda K^0$ decay~\cite{Lyu:2026rsm}.

The decay $\psi(3770)\to\pi^-\Xi^0\bar\Xi^+$ provides a complementary channel within this framework.
The three-body final state gives rise to the $\pi^-\Xi^0$ and $\pi^-\bar\Xi^+$ invariant-mass distributions.
Since the $\psi(3770)$ has isospin zero, both interactions contribute to the decay amplitude in the $|S|=2$, $I=1/2$ sector. The meson-baryon and meson-antibaryon amplitudes are related by charge conjugation.
Both invariant-mass distributions cover the \(\Xi(1620)\) and \(\Xi(1690)\) mass regions. These spectra provide information on the contributions from both $\pi\Xi$ resonances.
For the kaon mode, the $K^+\bar\Sigma^-$ threshold lies close to the $\Xi(1690)$ mass, and the corresponding mass distribution exhibits a strong dependence on the $\Xi(1690)$ dynamics.
The lower-lying $\Xi(1620)$ is located below the $K^+\bar\Sigma^-$ threshold and contributes to the spectrum through the coupled-channel scattering amplitude above threshold.
The pion and kaon modes provide complementary information on the $\pi\Xi$ and $\bar K\Sigma$ channels. A combined study of the two decays probes the same coupled-channel dynamics with production weights determined by SU(3) flavor symmetry.

In this work, we study $\psi(3770)\to K^+\Xi^0\bar\Sigma^-$
and $\psi(3770)\to\pi^-\Xi^0\bar\Xi^+$ with SU(3) flavor
symmetry and the chiral unitary approach. We derive the
intermediate-channel weights from two SU(3)-invariant
interactions. We evaluate the meson--baryon amplitudes in
the $S=-2$, $I=1/2$ and $S=-1$, $I=1$ sectors and use
charge conjugation for the meson--antibaryon amplitudes.
We combine the tree-level and rescattering contributions
coherently with the vector spin structure and calculate
all six two-body invariant-mass distributions. The
baryon--antibaryon spectra follow from projections of the
same three-body amplitudes. Comparison with the tree-level
spectra identifies the changes caused by final-state
interactions. 
The predicted distributions provide a basis for studying the meson--baryon dynamics associated with the low-lying $\Xi$ resonances in future measurements at BESIII.


\section{Formalism}
\label{sec:formalism}
\subsection{Flavor structure of the primary production}
\label{sec:flavor}
The $\psi(3770)$ is a $c\bar c$ state and is a singlet under SU(3) transformations of the light $u,d,s$ flavors. We denote the pseudoscalar-meson, baryon, and antibaryon matrices by $P$, $B$, and $\overline{B}$, respectively.  We use
\begin{equation}
P=\begin{pmatrix}
\dfrac{\pi^0}{\sqrt2}+\dfrac{\eta}{\sqrt3}&\pi^+&K^+\\[2pt]
\pi^-&-\dfrac{\pi^0}{\sqrt2}+\dfrac{\eta}{\sqrt3}&K^0\\[2pt]
K^-&\bar K^0&-\dfrac{\eta}{\sqrt3}
\end{pmatrix},
\label{eq:P}
\end{equation}
\begin{equation}
B=\begin{pmatrix}
\dfrac{\Sigma^0}{\sqrt2}+\dfrac{\Lambda}{\sqrt6}&\Sigma^+&p\\[2pt]
\Sigma^-&-\dfrac{\Sigma^0}{\sqrt2}+\dfrac{\Lambda}{\sqrt6}&n\\[2pt]
\Xi^-&\Xi^0&-\dfrac{2\Lambda}{\sqrt6}
\end{pmatrix},
\qquad
\overline{B}=\begin{pmatrix}
\dfrac{\bar\Sigma^0}{\sqrt2}+\dfrac{\bar\Lambda}{\sqrt6}&\bar\Sigma^+&\bar\Xi^+\\[2pt]
\bar\Sigma^-&-\dfrac{\bar\Sigma^0}{\sqrt2}+\dfrac{\bar\Lambda}{\sqrt6}&\bar\Xi^0\\[2pt]
\bar p&\bar n&-\dfrac{2\bar\Lambda}{\sqrt6}
\end{pmatrix}.
\label{eq:B}
\end{equation}
The meson matrix retains the $\eta$ component of the mixing convention used in Ref.~\cite{Bramon:1992kr}; the $\eta'$ field is omitted, 
since it does not play any role in the generation of the studied resonances.
The superscript on a charged antibaryon specifies  the actual electric charge. Accordingly, $\bar\Sigma^-$ is the antiparticle of $\Sigma^+$, and $\bar\Xi^+$ is the antiparticle of $\Xi^-$.

Since the baryon matrices have zero trace, the nonvanishing flavor invariants are $\langle\overline{B}PB\rangle$, $\langle\overline{B}BP\rangle$, and $\langle\overline{B}B\rangle\langle P\rangle$, where brackets denote a flavor trace. We retain the two single-trace SU(3)-invariant interactions
in the present calculation.
Large-$N_c$ counting indicates that  multiple-trace terms are suppressed~\cite{Manohar:1998xv,Abreu:2023yvf,Dai:2026zqn}.
Note also that $\langle P\rangle$ is also zero if no  $\eta-\eta'$  mixing is considered and $\eta$ belongs to the octet of mesons~\cite{He:2026mkf}.
We adopt this hierarchy in the present calculation.
The same two flavor structures were used in
Refs.~\cite{He:2026mkf,Dai:2026zqn,Lyu:2026rsm,Ren:2026ila,Lyu:2026ums,Ikeno:2026zpv}. The flavor source is written as
\begin{equation}
\mathcal F_\psi=
\widetilde A\langle\overline{B}PB\rangle
+\widetilde B\langle\overline{B}B P\rangle.\label{eq:source}
\end{equation}

The two coefficients are related to the symmetric and antisymmetric couplings by
\begin{equation}
\widetilde A=\widetilde D+\widetilde F,\qquad \widetilde B=\widetilde D-\widetilde F,
\label{eq:DF}
\end{equation}
where \(\widetilde D\) and \(\widetilde F\) denote the standard
symmetric and antisymmetric couplings~\cite{deSwart:1963pdg}. With the vector spin structure included, the corresponding production operator is
\begin{equation}
\mathcal L_\psi=\widetilde D\langle\overline{B}\gamma_\mu\gamma_5\{P,B\}\rangle\psi^\mu
+\widetilde F\langle\overline{B}\gamma_\mu\gamma_5[P,B]\rangle\psi^\mu.
\label{eq:L}
\end{equation}

For the two decays, we obtain the intermediate-channel weights
by expanding Eq.~\eqref{eq:source} with $\Xi^0$,
$\bar\Sigma^-$, or $\bar\Xi^+$ as the spectator. Factoring out a spectator $\Xi^0$ gives the meson--antibaryon source
\begin{align}
\mathcal S_{\Xi^0}={}&
 \widetilde A K^+\bar\Sigma^--\frac{\widetilde A}{\sqrt2}K^0\bar\Sigma^0
 +\frac{\widetilde A-2\widetilde B}{\sqrt6}K^0\bar\Lambda\notag\\
&+\widetilde B\pi^-\bar\Xi^+-\frac{\widetilde B}{\sqrt2}\pi^0\bar\Xi^0
 +\frac{\widetilde B-\widetilde A}{\sqrt3}\eta\bar\Xi^0.
\label{eq:Sxi}
\end{align}
With $\Xi^0$ as the spectator, both decays involve the
intermediate meson--antibaryon channels and production weights
given in Eq.~\eqref{eq:Sxi}. These channels rescatter into
$K^+\bar\Sigma^-$ in the kaon mode and $\pi^-\bar\Xi^+$
in the pion mode. For a spectator $\bar\Sigma^-$, the meson--baryon source is
\begin{align}
\mathcal S_{\bar\Sigma^-}={}&
 \widetilde A K^+\Xi^0
 +\frac{\widetilde B-\widetilde A}{\sqrt2}\pi^+\Sigma^0
 +\frac{\widetilde A-\widetilde B}{\sqrt2}\pi^0\Sigma^+\notag\\
&+\frac{\widetilde A+\widetilde B}{\sqrt6}\pi^+\Lambda
 +\frac{\widetilde A+\widetilde B}{\sqrt3}\eta\Sigma^+
 +\widetilde B\bar K^0p.
\label{eq:Ssigma}
\end{align}
For a spectator $\bar\Xi^+$, the source relevant to the pion mode is
\begin{align}
\mathcal S_{\bar\Xi^+}={}&
 \widetilde B\pi^-\Xi^0+\frac{\widetilde B}{\sqrt2}\pi^0\Xi^-
 +\frac{\widetilde A-2\widetilde B}{\sqrt6}K^-\Lambda\notag\\
&+\frac{\widetilde A}{\sqrt2}K^-\Sigma^0+\widetilde A\bar K^0\Sigma^-
 +\frac{\widetilde B-\widetilde A}{\sqrt3}\eta\Xi^-.
\label{eq:Sxibar}
\end{align}
Equations~\eqref{eq:Sxi}--\eqref{eq:Sxibar} are flavor identities obtained by expanding the two traces.
These coefficients specify the production weights in the
charge basis. 

\subsection{Isospin channels and meson--baryon scattering}
\label{sec:scattering}

We assume isospin conservation in the decay mode. For the $K^+\Xi^0$ channel with $S=-1$ and $I=1$, we include the coupled channels

\begin{equation}
\mathcal C_{-1}=\{\bar KN,\pi\Sigma,\pi\Lambda,\eta\Sigma,K\Xi\}.
\label{eq:channels1}
\end{equation}
For the other interacting pairs, the spectator carries isospin $1/2$, and an isoscalar source requires the interacting pair to have isospin $1/2$.
 We obtain the
meson--antibaryon amplitudes by charge conjugation of the
corresponding meson--baryon amplitudes in the $S=-2$ sector
\begin{equation}
\mathcal C_{-2}=\{\pi\Xi,\bar K\Lambda,\bar K\Sigma,\eta\Xi\}.
\label{eq:channels2}
\end{equation}
Charge conjugation relates $K^+\bar\Sigma^-$ to $K^-\Sigma^+$, and $\pi^-\bar\Xi^+$ to $\pi^+\Xi^-$.

The coupled-channel amplitudes are obtained in the on-shell chiral unitary approach~\cite{Oset:1997it,Oset:2001cn,Ramos:2002xh},
\begin{equation}
T(\sqrt{s})=[1-V(\sqrt{s})G(\sqrt{s})]^{-1}V(\sqrt{s}),
\label{eq:T}
\end{equation}
where $G$ is diagonal in channel space. The explicit evaluation of the potential gives
\begin{equation}
V_{ij}(\sqrt{s})=-\frac{C_{ij}}{4f^2}[k_i^0(\sqrt{s})+k_j^0(\sqrt{s})],
\qquad k_i^0(\sqrt{s})=\frac{s+m_i^2-M_i^2}{2\sqrt{s}}.
\label{eq:V}
\end{equation}
Here, $m_i$ and $M_i$ are the meson and baryon masses in channel $i$. 
The  $C_{ij}$ coefficients in isospin basis are shown in Tables~\ref{tab:C2}, \ref{tab:C1}.

\begin{table}[H]
\centering
\caption{Coefficients $C_{ij}=C_{ji}$ in the $S=-2$, $I=1/2$ sector, in the channel convention of Ref.~\cite{Ramos:2002xh}.}
\label{tab:C2}
\begin{tabular}{lrrrr}
\toprule
 & $\pi\Xi$ & $\bar K\Lambda$ & $\bar K\Sigma$ & $\eta\Xi$\\
\hline
$\pi\Xi$ & $2$ & $-3/2$ & $-1/2$ & $0$\\
$\bar K\Lambda$ & & $0$ & $0$ & $-3/2$\\
$\bar K\Sigma$ & & & $2$ & $3/2$\\
$\eta\Xi$ & & & & $0$\\
\hline
\end{tabular}
\end{table}
\begin{table}[H]
\centering
\caption{Symmetric coefficients retained for the $S=-1$, $I=1$ sector in the benchmark formulation.  The construction follows the framework of Refs.~\cite{Oset:1997it,Oset:2001cn}.}
\label{tab:C1}
\begin{tabular}{lrrrrr}
\toprule
 & $\bar KN$ & $\pi\Sigma$ & $\pi\Lambda$ & $\eta\Sigma$ & $K\Xi$\\
\hline
$\bar KN$ & $1$ & $-1$ & $-\sqrt{3/2}$ & $-\sqrt{3/2}$ & $0$\\
$\pi\Sigma$ & & $2$ & $0$ & $0$ & $1$\\
$\pi\Lambda$ & & & $0$ & $0$ & $-\sqrt{3/2}$\\
$\eta\Sigma$ & & & & $0$ & $-\sqrt{3/2}$\\
$K\Xi$ & & & & & $1$\\
\hline
\end{tabular}
\end{table}

The loop function is regularized by the three-momentum cutoff $q_{\rm max}$,
\begin{equation}
G_i(\sqrt{s})=\int_{|\bm q|<q_{\rm max}}\frac{d^3q}{(2\pi)^3}
\frac{M_i}{2\omega_i(q)E_i(q)}
\frac{1}{\sqrt{s}-\omega_i(q)-E_i(q)+i\epsilon},
\label{eq:G}
\end{equation}
with $\omega_i(q)=\sqrt{m_i^2+q^2}$ and $E_i(q)=\sqrt{M_i^2+q^2}$. The benchmark parameters are
\begin{equation}
f=1.15f_\pi,\qquad f_\pi=93\,\mathrm{MeV},\qquad q_{\rm max}=630\,\mathrm{MeV}.
\label{eq:params}
\end{equation}

\subsection{Rescattering mechanisms in the two decays}
\label{sec:rescattering}

We label the final particles by
\begin{equation}
(1,2,3)=
\begin{cases}
(\Xi^0,K^+,\bar\Sigma^-),&\text{kaon mode},\\
(\Xi^0,\pi^-,\bar\Xi^+),&\text{pion mode}.
\end{cases}
\label{eq:labels}
\end{equation}
The variables $M_{12}$ and $M_{23}$ are the meson--baryon and
meson--antibaryon invariant masses, respectively, while $M_{13}$
is the baryon--antibaryon invariant mass. The two rescattering
mechanisms have particle 1 or particle 3 as the spectator.

\begin{figure}[H]
\centering
  \includegraphics[width=0.63\textwidth]{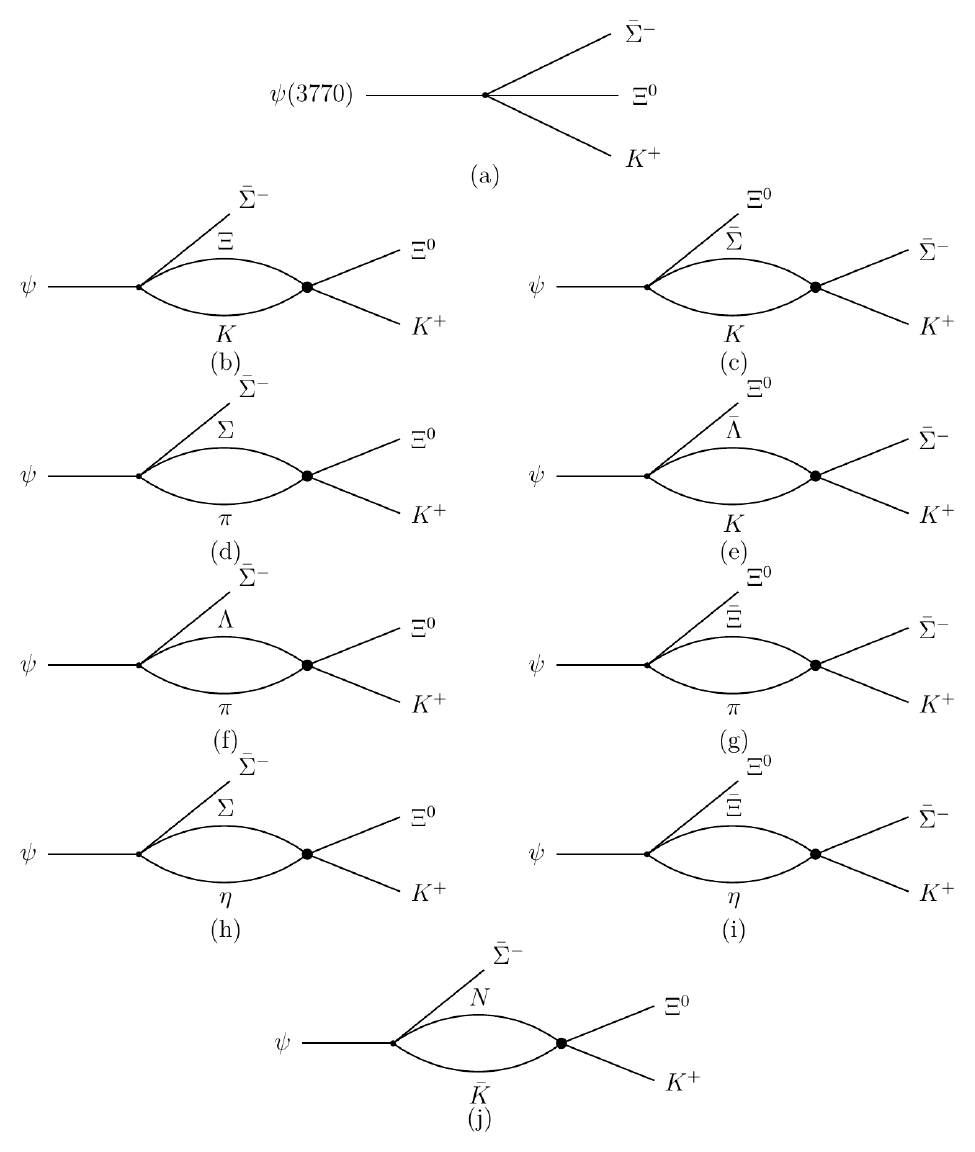}
\caption{
Terms contributing to
$\psi(3770)\to K^+\Xi^0\bar\Sigma^-$.
Diagram (a) represents direct tree-level production. In diagrams (b), (d), (f), (h), and (j), the $\bar\Sigma^-$ is a spectator, and the intermediate $K\Xi$, $\pi\Sigma$, $\pi\Lambda$, $\eta\Sigma$, and $\bar K N$ channels, respectively, rescatter into $K^+\Xi^0$. In diagrams (c), (e), (g), and (i), the $\Xi^0$ is a spectator, and the intermediate $K\bar\Sigma$, $K\bar\Lambda$, $\pi\bar\Xi$, and $\eta\bar\Xi$ channels, respectively, rescatter into $K^+\bar\Sigma^-$.
}
\label{fig:kaon-diagrams}
\end{figure}

\begin{figure}[H]
\centering
  \includegraphics[width=0.63\textwidth]{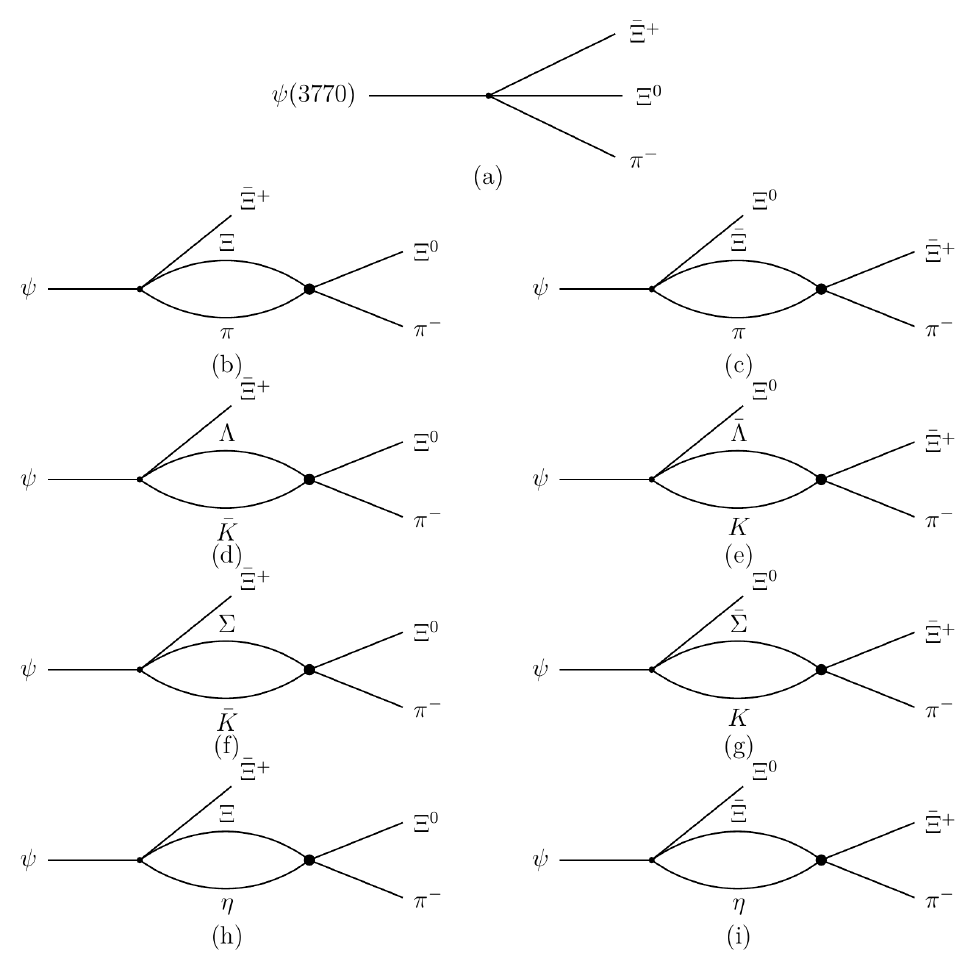}
\caption{
Terms contributing to
$\psi(3770)\to\pi^-\Xi^0\bar\Xi^+$.
Diagram (a) represents direct tree-level production.
In diagrams (b), (d), (f), and (h), the $\bar\Xi^+$ is a
spectator, and the intermediate $\pi\Xi$, $\bar K\Lambda$,
$\bar K\Sigma$, and $\eta\Xi$ channels, respectively,
rescatter into $\pi^-\Xi^0$.
In diagrams (c), (e), (g), and (i), the $\Xi^0$ is a
spectator, and the intermediate $\pi\bar\Xi$,
$K\bar\Lambda$, $K\bar\Sigma$, and $\eta\bar\Xi$
channels, respectively, rescatter into $\pi^-\bar\Xi^+$.
}
\label{fig:pion-diagrams}
\end{figure}

The direct-production and rescattering mechanisms for the kaon
and pion modes are shown in Figs.~\ref{fig:kaon-diagrams} and
\ref{fig:pion-diagrams}, respectively. Diagram (a) in each figure represents the tree-level contribution to the corresponding decay. In the
rescattering diagrams, a meson--baryon or meson--antibaryon pair
interacts while the remaining baryon or antibaryon acts as a
spectator. 

We denote the two rescattering contributions by
$\mathcal R_{\alpha,23}$ and $\mathcal R_{\alpha,12}$, where
$\alpha=K,\pi$ labels the decay mode.
All loop functions and scattering amplitudes in each expression
are evaluated at the corresponding invariant mass.
In the $\bar\Sigma^-$-spectator diagrams in
Fig.~\ref{fig:kaon-diagrams} the rescattering terms contribute to $\mathcal R_{K,12}$, and the
$\Xi^0$-spectator diagrams contribute to $\mathcal R_{K,23}$.
The $\bar\Xi^+$- and $\Xi^0$-spectator diagrams in
Fig.~\ref{fig:pion-diagrams} contribute to $\mathcal R_{\pi,12}$ and
$\mathcal R_{\pi,23}$, respectively. 
In the particle-basis the expressions are

\begin{align}
\mathcal R_{K,23}(\sqrt{s})={}&
 \widetilde A\,G_{K^+\bar\Sigma^-}
 t_{K^+\bar\Sigma^-\to K^+\bar\Sigma^-}
 -\frac{\widetilde A}{\sqrt2}G_{K^0\bar\Sigma^0}
 t_{K^0\bar\Sigma^0\to K^+\bar\Sigma^-}
\notag\\
&+\frac{\widetilde A-2\widetilde B}{\sqrt6}G_{K^0\bar\Lambda}
 t_{K^0\bar\Lambda\to K^+\bar\Sigma^-}
 +\widetilde B\,G_{\pi^-\bar\Xi^+}
 t_{\pi^-\bar\Xi^+\to K^+\bar\Sigma^-}
\notag\\
&-\frac{\widetilde B}{\sqrt2}G_{\pi^0\bar\Xi^0}
 t_{\pi^0\bar\Xi^0\to K^+\bar\Sigma^-}
 +\frac{\widetilde B-\widetilde A}{\sqrt3}G_{\eta\bar\Xi^0}
 t_{\eta\bar\Xi^0\to K^+\bar\Sigma^-},
\label{eq:RK23full}
\end{align}
Which, by means of charge conjugation symmetry 
\begin{equation}
t_{\bar\alpha\to\bar\beta}(\sqrt{s})
=t_{\alpha\to\beta}(\sqrt{s}),\qquad
G_{\bar\alpha}(\sqrt{s})=G_\alpha(\sqrt{s}),
\label{eq:CC-isospin}
\end{equation}
where the bar denotes charge conjugation of both particles
in a given channel in a given channel and Eq.~\eqref{eq:RK23full} can be written as
\begin{align}
\mathcal R_{K,23}(\sqrt{s})={}&
 \widetilde A\,G_{K^-\Sigma^+}
 t_{K^-\Sigma^+\to K^-\Sigma^+}
 -\frac{\widetilde A}{\sqrt2}G_{\bar K^0\Sigma^0}
 t_{\bar K^0\Sigma^0\to K^-\Sigma^+}
\notag\\
&+\frac{\widetilde A-2\widetilde B}{\sqrt6}G_{\bar K^0\Lambda}
 t_{\bar K^0\Lambda\to K^-\Sigma^+}
 +\widetilde B\,G_{\pi^+\Xi^-}
 t_{\pi^+\Xi^-\to K^-\Sigma^+}
\notag\\
&-\frac{\widetilde B}{\sqrt2}G_{\pi^0\Xi^0}
 t_{\pi^0\Xi^0\to K^-\Sigma^+}
 +\frac{\widetilde B-\widetilde A}{\sqrt3}G_{\eta\Xi^0}
 t_{\eta\Xi^0\to K^-\Sigma^+},
\label{eq:RK23full_con}
\end{align}
and
\begin{align}
\mathcal R_{K,12}(\sqrt{s})={}&
 \widetilde A\,G_{K^+\Xi^0}t_{K^+\Xi^0\to K^+\Xi^0}
 +\frac{\widetilde B-\widetilde A}{\sqrt2}G_{\pi^+\Sigma^0}
 t_{\pi^+\Sigma^0\to K^+\Xi^0}
\notag\\
&+\frac{\widetilde A-\widetilde B}{\sqrt2}G_{\pi^0\Sigma^+}
 t_{\pi^0\Sigma^+\to K^+\Xi^0}
 +\frac{\widetilde A+\widetilde B}{\sqrt6}G_{\pi^+\Lambda}
 t_{\pi^+\Lambda\to K^+\Xi^0}
\notag\\
&+\frac{\widetilde A+\widetilde B}{\sqrt3}G_{\eta\Sigma^+}
 t_{\eta\Sigma^+\to K^+\Xi^0}
 +\widetilde B\,G_{\bar K^0p}t_{\bar K^0p\to K^+\Xi^0}.
\label{eq:RK12full}
\end{align}
Equation~\eqref{eq:RK23full_con} is evaluated at $\sqrt{s}=M_{23}$, whereas
Eq.~\eqref{eq:RK12full} is evaluated at $\sqrt{s}=M_{12}$.

For the pion mode, we have

\begin{align}
\mathcal R_{\pi,23}(\sqrt{s})={}&
 \widetilde A\,G_{K^+\bar\Sigma^-}
 t_{K^+\bar\Sigma^-\to\pi^-\bar\Xi^+}
 -\frac{\widetilde A}{\sqrt2}G_{K^0\bar\Sigma^0}
 t_{K^0\bar\Sigma^0\to\pi^-\bar\Xi^+}
\notag\\
&+\frac{\widetilde A-2\widetilde B}{\sqrt6}G_{K^0\bar\Lambda}
 t_{K^0\bar\Lambda\to\pi^-\bar\Xi^+}
 +\widetilde B\,G_{\pi^-\bar\Xi^+}
 t_{\pi^-\bar\Xi^+\to\pi^-\bar\Xi^+}
\notag\\
&-\frac{\widetilde B}{\sqrt2}G_{\pi^0\bar\Xi^0}
 t_{\pi^0\bar\Xi^0\to\pi^-\bar\Xi^+}
 +\frac{\widetilde B-\widetilde A}{\sqrt3}G_{\eta\bar\Xi^0}
 t_{\eta\bar\Xi^0\to\pi^-\bar\Xi^+},
\label{eq:Rpi23full}
\end{align}
which using charge conjugation symmetry can be written as
\begin{align}
\mathcal R_{\pi,23}(\sqrt{s})={}&
 \widetilde A\,G_{K^-\Sigma^+}
 t_{K^-\Sigma^+\to\pi^+\Xi^-}
 -\frac{\widetilde A}{\sqrt2}G_{\bar K^0\Sigma^0}
 t_{\bar K^0\Sigma^0\to\pi^+\Xi^-}
\notag\\
&+\frac{\widetilde A-2\widetilde B}{\sqrt6}G_{\bar K^0\Lambda}
 t_{\bar K^0\Lambda\to\pi^+\Xi^-}
 +\widetilde B\,G_{\pi^+\Xi^-}
 t_{\pi^+\Xi^-\to\pi^+\Xi^-}
\notag\\
&-\frac{\widetilde B}{\sqrt2}G_{\pi^0\Xi^0}
 t_{\pi^0\Xi^0\to\pi^+\Xi^-}
 +\frac{\widetilde B-\widetilde A}{\sqrt3}G_{\eta\Xi^0}
 t_{\eta\Xi^0\to\pi^+\Xi^-},
\label{eq:Rpi23full}
\end{align}
and
\begin{align}
\mathcal R_{\pi,12}(\sqrt{s})={}&
 \widetilde B\,G_{\pi^-\Xi^0}t_{\pi^-\Xi^0\to\pi^-\Xi^0}
 +\frac{\widetilde B}{\sqrt2}G_{\pi^0\Xi^-}
 t_{\pi^0\Xi^-\to\pi^-\Xi^0}
\notag\\
&+\frac{\widetilde A-2\widetilde B}{\sqrt6}G_{K^-\Lambda}
 t_{K^-\Lambda\to\pi^-\Xi^0}
 +\frac{\widetilde A}{\sqrt2}G_{K^-\Sigma^0}
 t_{K^-\Sigma^0\to\pi^-\Xi^0}
\notag\\
&+\widetilde A\,G_{\bar K^0\Sigma^-}
 t_{\bar K^0\Sigma^-\to\pi^-\Xi^0}
 +\frac{\widetilde B-\widetilde A}{\sqrt3}G_{\eta\Xi^-}
 t_{\eta\Xi^-\to\pi^-\Xi^0}.
\label{eq:Rpifull_conj}
\end{align}
Here $\sqrt{s}=M_{23}$ in Eq.~\eqref{eq:Rpi23full} and $\sqrt{s}=M_{12}$ in
Eq.~\eqref{eq:Rpifull_conj}. Although $\mathcal R_{K,23}$ and $\mathcal R_{\pi,23}$
originate from the same $\Xi^0$-spectator source, their final
scattering channels are different. 

{

\subsubsection{Isospin decomposition}
\label{sec:rescattering-isospin}

We express the rescattering contributions in terms of the
isospin amplitudes $t^I_{i\to j}(\sqrt{s})=T^I_{ji}(\sqrt{s})$ of Eq.~\eqref{eq:T} for the
channels in Tables~\ref{tab:C2} and \ref{tab:C1}.
The transformation includes the Clebsch--Gordan coefficients
for both the initial and final charge states.
The single-particle phases are specified by the multiplets
\begin{equation}
\begin{gathered}
(-|\pi^+\rangle,|\pi^0\rangle,|\pi^-\rangle),\qquad
(-|\Sigma^+\rangle,|\Sigma^0\rangle,|\Sigma^-\rangle),
\\
(|K^+\rangle,|K^0\rangle),\qquad
(|\bar K^0\rangle,-|K^-\rangle),
\\
(|\Xi^0\rangle,-|\Xi^-\rangle),\qquad
(|p\rangle,|n\rangle).
\end{gathered}
\label{eq:iso-multiplets}
\end{equation}
The entries are ordered by decreasing $I_3$. The $\eta$ and
$\Lambda$ are isospin singlets. We use the Condon--Shortley
convention and couple the meson to the baryon in that order.

For the $\bar\Xi^+$-spectator contribution, the relevant
$S=-2$, $I=1/2$, $I_3=-1/2$ states are
\begin{align}
|\pi\Xi;\tfrac12,-\tfrac12\rangle
 &=-\sqrt{\frac23}|\pi^-\Xi^0\rangle
   -\frac{1}{\sqrt3}|\pi^0\Xi^-\rangle; \qquad 
|\pi\Xi;\tfrac12,\tfrac12\rangle
 =\sqrt{\frac23}|\pi^+\Xi^-\rangle
   -\frac{1}{\sqrt3}|\pi^0\Xi^0\rangle;
\notag\\
|\bar K\Lambda;\tfrac12,-\tfrac12\rangle
 &=-|K^-\Lambda\rangle; \qquad\qquad\qquad\qquad\qquad
|\bar K\Lambda;\tfrac12,\tfrac12\rangle
 =|\bar K^0\Lambda\rangle;
\notag\\
|\bar K\Sigma;\tfrac12,-\tfrac12\rangle
 &=\frac{1}{\sqrt3}|K^-\Sigma^0\rangle
   +\sqrt{\frac23}|\bar K^0\Sigma^-\rangle; \qquad
|\bar K\Sigma;\tfrac12,\tfrac12\rangle
 =-\sqrt{\frac23}|K^-\Sigma^+\rangle
   +\sqrt{\frac13}|\bar K^0\Sigma^0\rangle; 
\notag\\
|\eta\Xi;\tfrac12,-\tfrac12\rangle
 &=-|\eta\Xi^-\rangle; \qquad\qquad\qquad\qquad\qquad
|\eta\Xi;\tfrac12,\tfrac12\rangle
 =|\eta\Xi^0\rangle.
\label{eq:CG-S2-minus}
\end{align}

For the $\bar\Sigma^-$-spectator contribution, the
$S=-1$, $I=1$, $I_3=1$ states are
\begin{align}
|\bar KN;1,1\rangle
 &=|\bar K^0p\rangle,
\notag\\
|\pi\Sigma;1,1\rangle
 &=\frac{1}{\sqrt2}
   \bigl(-|\pi^+\Sigma^0\rangle+|\pi^0\Sigma^+\rangle\bigr),
\notag\\
|\pi\Lambda;1,1\rangle
 &=-|\pi^+\Lambda\rangle,
\notag\\
|\eta\Sigma;1,1\rangle
 &=-|\eta\Sigma^+\rangle,
\notag\\
|K\Xi;1,1\rangle
 &=|K^+\Xi^0\rangle.
\label{eq:CG-S1}
\end{align}

\subsubsection{Rescattering amplitudes in the isospin basis}
\label{sec:R-isospin}

We evaluate the two-body amplitudes in the isospin limit. The production
weights in Eqs.~\eqref{eq:Sxi} and \eqref{eq:Sxibar}
project the $|S|=2$ intermediate states onto $I=1/2$.
The $I=3/2$ contributions cancel in the weighted
charge-channel sums. The following expressions include
both the initial- and final-state Clebsch--Gordan factors.

Using the isospin convention specified above, the
charge-channel sums in Eqs.~\eqref{eq:RK23full_con}, \eqref{eq:RK12full}, \eqref{eq:Rpi23full},  and \eqref{eq:Rpifull_conj} take the following form in the isospin basis.
For the kaon mode, the rescattering amplitudes are
\begingroup

\begin{align}
\mathcal R_{K,23}(\sqrt{s})={}&
 \widetilde A\,G_{\bar K\Sigma}
 t^{1/2}_{\bar K\Sigma\to\bar K\Sigma}
 -\frac{\widetilde A-2\widetilde B}{3}G_{\bar K\Lambda}
 t^{1/2}_{\bar K\Lambda\to\bar K\Sigma}
\notag\\
&-\widetilde B\,G_{\pi\Xi}t^{1/2}_{\pi\Xi\to\bar K\Sigma}
 -\frac{\sqrt2(\widetilde B-\widetilde A)}{3}G_{\eta\Xi}
 t^{1/2}_{\eta\Xi\to\bar K\Sigma},
\label{eq:RK23-isospin}
\end{align}
\endgroup
and
\begin{align}
\mathcal R_{K,12}(\sqrt{s})={}&
 \widetilde A\,G_{K\Xi}t^1_{K\Xi\to K\Xi}
 +(\widetilde A-\widetilde B)G_{\pi\Sigma}t^1_{\pi\Sigma\to K\Xi}
\notag\\
&-\frac{\widetilde A+\widetilde B}{\sqrt6}G_{\pi\Lambda}
 t^1_{\pi\Lambda\to K\Xi}
 -\frac{\widetilde A+\widetilde B}{\sqrt3}G_{\eta\Sigma}
 t^1_{\eta\Sigma\to K\Xi}
\notag\\
&+\widetilde B\,G_{\bar KN}t^1_{\bar KN\to K\Xi}.
\label{eq:RK12-isospin}
\end{align}
The scattering amplitudes in Eqs.~\eqref{eq:RK23-isospin}
and \eqref{eq:RK12-isospin} belong to the $S=-2$, $I=1/2$
and $S=-1$, $I=1$ sectors, respectively.

For the pion mode, we obtain
\begin{align}
\mathcal R_{\pi,23}(\sqrt{s})={}&
 \widetilde B\,G_{\pi\Xi}t^{1/2}_{\pi\Xi\to\pi\Xi}
 +\frac{\widetilde A-2\widetilde B}{3}G_{\bar K\Lambda}
 t^{1/2}_{\bar K\Lambda\to\pi\Xi}
\notag\\
&-\widetilde A\,G_{\bar K\Sigma}t^{1/2}_{\bar K\Sigma\to\pi\Xi}
 +\frac{\sqrt2(\widetilde B-\widetilde A)}{3}G_{\eta\Xi}
 t^{1/2}_{\eta\Xi\to\pi\Xi},
\label{eq:Rpi23-isospin}
\end{align}
and
\begin{align}
\mathcal R_{\pi,12}(\sqrt{s})={}&
 \widetilde B\,G_{\pi\Xi}t^{1/2}_{\pi\Xi\to\pi\Xi}
 +\frac{\widetilde A-2\widetilde B}{3}G_{\bar K\Lambda}
 t^{1/2}_{\bar K\Lambda\to\pi\Xi}
\notag\\
&-\widetilde A\,G_{\bar K\Sigma}t^{1/2}_{\bar K\Sigma\to\pi\Xi}
 +\frac{\sqrt2(\widetilde B-\widetilde A)}{3}G_{\eta\Xi}
 t^{1/2}_{\eta\Xi\to\pi\Xi}.
\label{eq:Rpi12-isospin}
\end{align}
 The two functions have
the same form with isospin and charge-conjugation symmetry,
\begin{equation}
\mathcal R_{\pi,23}(\sqrt{s})=\mathcal R_{\pi,12}(\sqrt{s}),
\label{eq:Rpi-equality}
\end{equation}
In the decay amplitude,
$\mathcal R_{\alpha,23}$ is evaluated at $\sqrt{s}=M_{23}$ and
$\mathcal R_{\alpha,12}$ at $\sqrt{s}=M_{12}$, for $\alpha=K,\pi$.
Equations~\eqref{eq:RK23-isospin}--\eqref{eq:Rpi12-isospin}
require only the isospin channels in Tables~\ref{tab:C2} and
\ref{tab:C1}.
}

In addition we have to add the tree level contribution, which are given by $h_K$  for the $K$ decay mode as  
 $h_\pi$ for the $\pi$ decay mode given by \begin{equation}
 h_K=\widetilde A,\qquad h_\pi=\widetilde B.
\label{eq:bilinear}
\end{equation}

\subsection{Spin structure of the decay amplitude}
\label{sec:spin}
The vector nature of the $\psi(3770)$ requires the polarization vector $\epsilon^\mu$. In the rest frame of $\psi(3770)$ with $\epsilon^0=0$, the production operator of Eq.~\eqref{eq:L} gives, 
\begin{equation}
-\bar u(\bm p_1)\gamma_\mu\gamma_5v(\bm p_3)\epsilon^\mu
=\bar u(\bm p_1)\gamma^i\gamma_5v(\bm p_3)\epsilon^i.
\label{eq:bilinear}
\end{equation}
Keeping terms linear in the baryon three-momenta, we use
\begin{equation}
u(\bm p_1)=\begin{pmatrix}\chi_r\\
\dfrac{\bm\sigma\cdot\bm p_1}{2m_1}\chi_r\end{pmatrix},
\qquad
v(\bm p_3)=\begin{pmatrix}
\dfrac{\bm\sigma\cdot\bm p_3}{2m_3}\chi'_{r'}\\\chi'_{r'}
\end{pmatrix}.
\label{eq:spinors}
\end{equation}
The symbols $m_1$ and $m_3$ denote the final baryon and antibaryon masses. The reduction of the axial-vector bilinear is
\begin{equation}
\bar u\gamma^i\gamma_5v=
\chi_r^\dagger\left[
\frac{p_1^i}{2m_1}+\frac{p_3^i}{2m_3}
+i\epsilon_{ijk}\sigma_k\left(\frac{p_3^j}{2m_3}-\frac{p_1^j}{2m_1}\right)
\right]\chi'_{r'}.
\label{eq:reduction}
\end{equation}
Here $\epsilon_{ijk}$ is the Levi-Civita symbol, and repeated spatial indices are summed.

In the low-momentum spectator approximation, we take the
production factors outside the $S$-wave loop integral. We define the operators
\begin{equation}
\mathcal O_1^i=\frac{p_1^i}{2m_1}-i\epsilon_{ijk}\sigma_k\frac{p_1^j}{2m_1},
\qquad
\mathcal O_3^i=\frac{p_3^i}{2m_3}+i\epsilon_{ijk}\sigma_k\frac{p_3^j}{2m_3}.
\label{eq:operators}
\end{equation}
The introduction of the $\mathcal O_1^i$, $\mathcal O_3^i$ operators is useful because in the rescattering terms involving $\mathcal R_{\alpha,12}$ the terms containing $p_1^i$ (for the baryon) would involve loops contain  $p_1^i$ and the scattering amplitude in $S-$wave, which will cancel. Hence only the $\mathcal O_3^i$  term will contribute.
Similarly, in the rescattering terms involving $\mathcal R_{\alpha,23}$  only the $\mathcal O_1^i$ term will contribute. Hence, we can write the amplitude as 
\begin{equation}
\mathcal M_\alpha=
\chi_r^\dagger\left(D_\alpha \mathcal O_1^i
+D'_\alpha \mathcal O_3^i\right)\chi'_{r'}\epsilon^i.
\label{eq:amp}
\end{equation}
where $D_\alpha,\,D'_\alpha$ are given by,
\begin{align}
D_K(M_{23})
 &=\widetilde A+\mathcal R_{K,23},
\notag\\
D'_K(M_{12})
 &=\widetilde A+\mathcal R_{K,12},
\notag\\
D_\pi(M_{23})
 &=\widetilde B+\mathcal R_{\pi,23},
\notag\\
D'_\pi(M_{12})
 &=\widetilde B+\mathcal R_{\pi,12}.
\label{eq:D-charge-sums}
\end{align}
Summing over the final spins and averaging over the three initial vector polarizations yields
\begin{align}
\overline{\sum}|\mathcal M_\alpha|^2
=\frac13\Bigg[&6|D_\alpha|^2\frac{|\bm p_1|^2}{4m_1^2}
+6|D'_\alpha|^2\frac{|\bm p_3|^2}{4m_3^2}\notag\\
&-4\operatorname{Re}(D_\alpha D_\alpha^{\prime *})
\frac{\bm p_1\cdot\bm p_3}{4m_1m_3}\Bigg].
\label{eq:spinaverage}
\end{align}

\subsection{Invariant-mass distributions}
\label{sec:phase}
The three invariant masses satisfy
\begin{equation}
M_{12}^2+M_{23}^2+M_{13}^2=M_\psi^2+m_1^2+m_2^2+m_3^2,
\label{eq:sum}
\end{equation}
where $m_2$ is the kaon or pion mass. In the $\psi$ rest frame,
\begin{align}
E_1&=\frac{M_\psi^2+m_1^2-M_{23}^2}{2M_\psi},&
|\bm p_1|&=\frac{\lambda^{1/2}(M_\psi^2,m_1^2,M_{23}^2)}{2M_\psi},\notag\\
E_3&=\frac{M_\psi^2+m_3^2-M_{12}^2}{2M_\psi},&
|\bm p_3|&=\frac{\lambda^{1/2}(M_\psi^2,m_3^2,M_{12}^2)}{2M_\psi},
\label{eq:kinematics}
\end{align}
with $\lambda(x,y,z)=x^2+y^2+z^2-2xy-2xz-2yz$. The scalar product in Eq.~\eqref{eq:spinaverage} is
\begin{equation}
\bm p_1\cdot\bm p_3=
\frac{m_1^2+m_3^2+2E_1E_3-M_{13}^2}{2}.
\label{eq:dot}
\end{equation}
Using the baryon normalization of Mandl and Shaw~\cite{MandlShaw2010}, the double-differential width is
\begin{equation}
\frac{d^2\Gamma_\alpha}{dM_{12}\,dM_{23}}=
\frac{1}{(2\pi)^3}\frac{(2m_1)(2m_3)}{32M_\psi^3}
\overline{\sum}|\mathcal M_\alpha|^2(2M_{12})(2M_{23}).
\label{eq:width}
\end{equation}
The factors $2m_1$ and $2m_3$ belong to the baryon and antibaryon fields. 
For fixed $M_{12}$, the allowed interval of $M_{23}$ follows from the energies in the rest frame of particles 1 and 2,
\begin{align}
E_2^*&=\frac{M_{12}^2-m_1^2+m_2^2}{2M_{12}},&
q_2^*&=\sqrt{(E_2^*)^2-m_2^2},\notag\\
E_3^*&=\frac{M_\psi^2-M_{12}^2-m_3^2}{2M_{12}},&
q_3^*&=\sqrt{(E_3^*)^2-m_3^2}.
\label{eq:limits1}
\end{align}
The limits are
\begin{equation}
(M_{23}^2)_{\max/\min}=(E_2^*+E_3^*)^2-(q_2^*\mp q_3^*)^2.
\label{eq:limits2}
\end{equation}
Integrating Eq.~\eqref{eq:width} over this interval gives $d\Gamma_\alpha/dM_{12}$. 
Formulas for other spectra follow by making cyclical permutations of the indices. All three projections for a given decay must come from the same two-dimensional amplitude.
The tree-level comparison is obtained by setting $\mathcal R_{\alpha,12}=\mathcal R_{\alpha,23}=0$, while keeping the spin factors and exact three-body phase space.

\section{Numerical results}
\label{sec:results}

The spectra discussed below correspond to the benchmark parameters in Eq.~\eqref{eq:params} and
\begin{equation}
\widetilde A=1,\qquad \frac{\widetilde A}{\widetilde B}=2.8.
\label{eq:AB}
\end{equation}
Motivated by the analysis of $\psi(3686)\to\Lambda\bar\Lambda\eta$
in Ref.~\cite{Ikeno:2026zpv}, we adopt this ratio as a reference
value for $\psi(3770)$, take $\widetilde A$ and $\widetilde B$ to be real, and leave
the overall normalization arbitrary.
This {ratio} is also consistent with results reported in Ref.~\cite{Ikeno:2026zpv}.

Figures~\ref{fig:kaon} and \ref{fig:pion} show the calculated
invariant-mass distributions, with solid curves for the full result and dashed curves for the tree-level reference.  The pion--cascade panels display only the low-mass region.
Both decays share the coefficients $\widetilde A$ and $\widetilde B$, with tree-level
amplitudes proportional to $\widetilde A$ for the kaon mode and $\widetilde B$ for
the pion mode. For each decay, we use the same production
parameters and overall normalization for the full and
tree-level spectra.

{

\subsection{The \texorpdfstring{$K^+\Xi^0\bar\Sigma^-$}{K+ Xi0 anti-Sigma-} final state}
\label{sec:kaonresults}

The results for the kaon mode are shown in Fig.~\ref{fig:kaon}.
The $K^+\Xi^0$ spectrum rises from threshold near
$1.81\,\mathrm{GeV}$ and develops a broad maximum around
$2.2\,\mathrm{GeV}$. {The full result lies below the tree-level curve over
most of the allowed invariant-mass range.}
This distribution includes the $S=-1$, $I=1$ interaction
and the kinematic reflection of the $K^+\bar\Sigma^-$
dynamics.
\begin{figure}[H]
\centering
\includegraphics[width=0.3\textwidth]{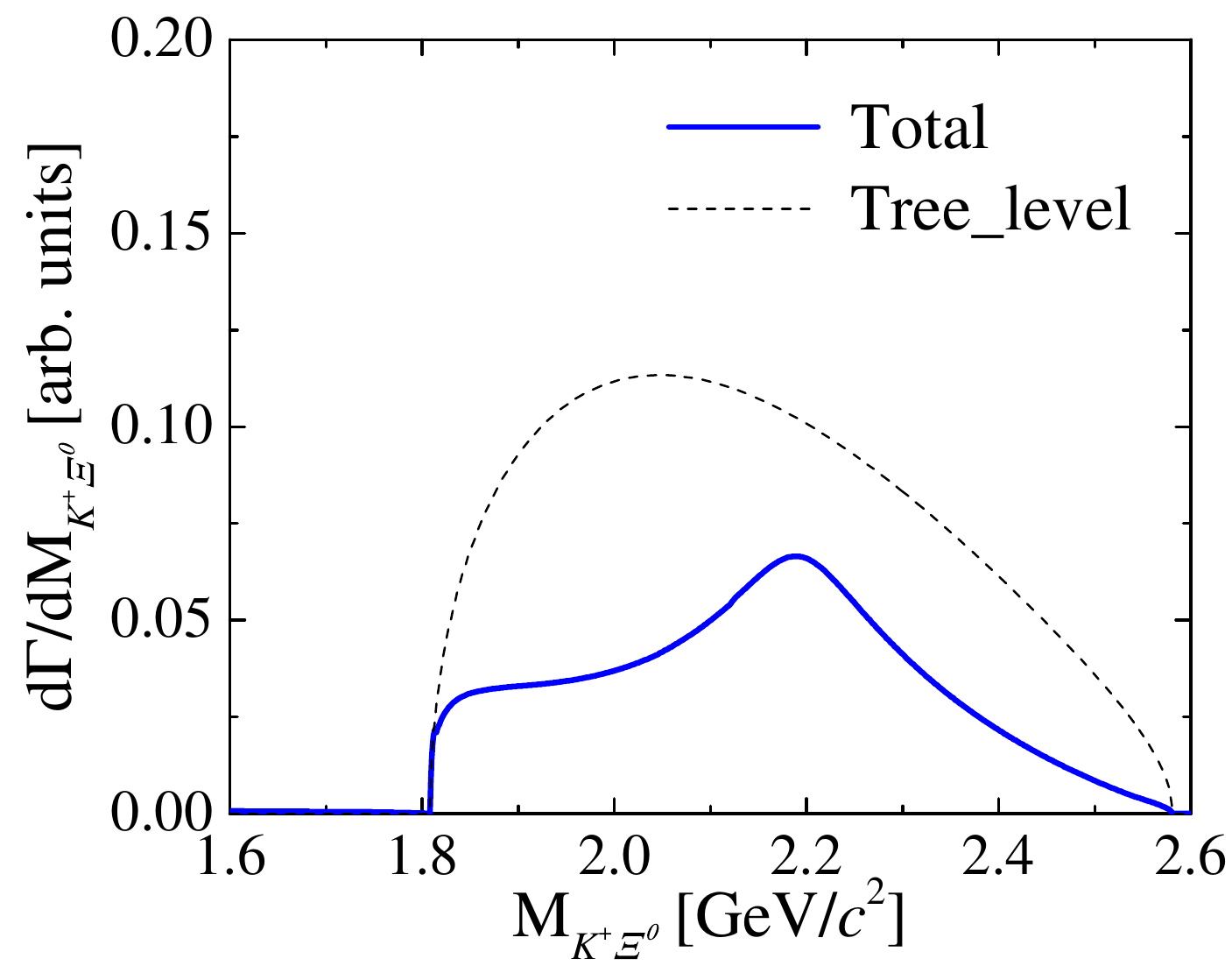}
  \includegraphics[width=0.3\textwidth]{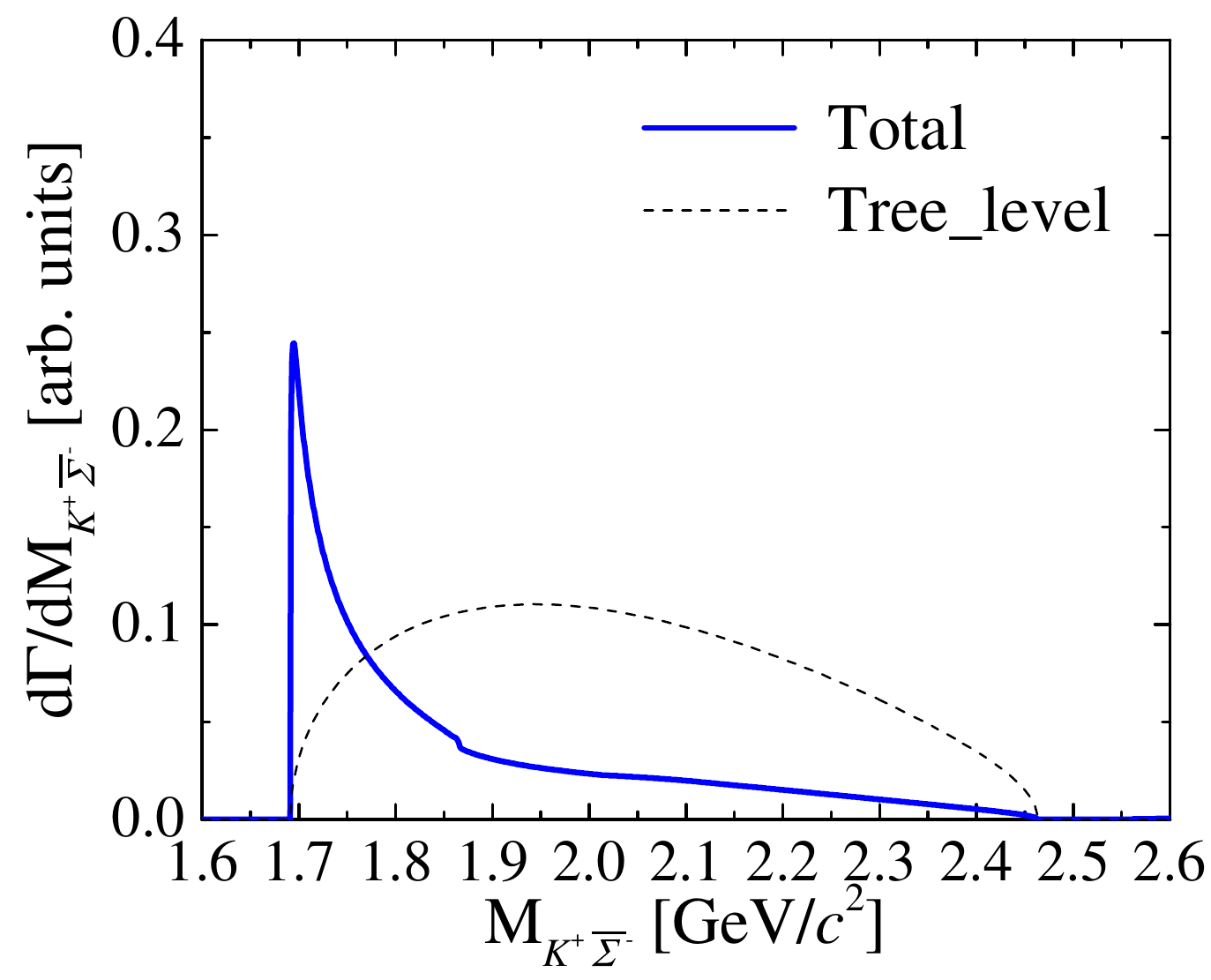}
  \includegraphics[width=0.3\textwidth]{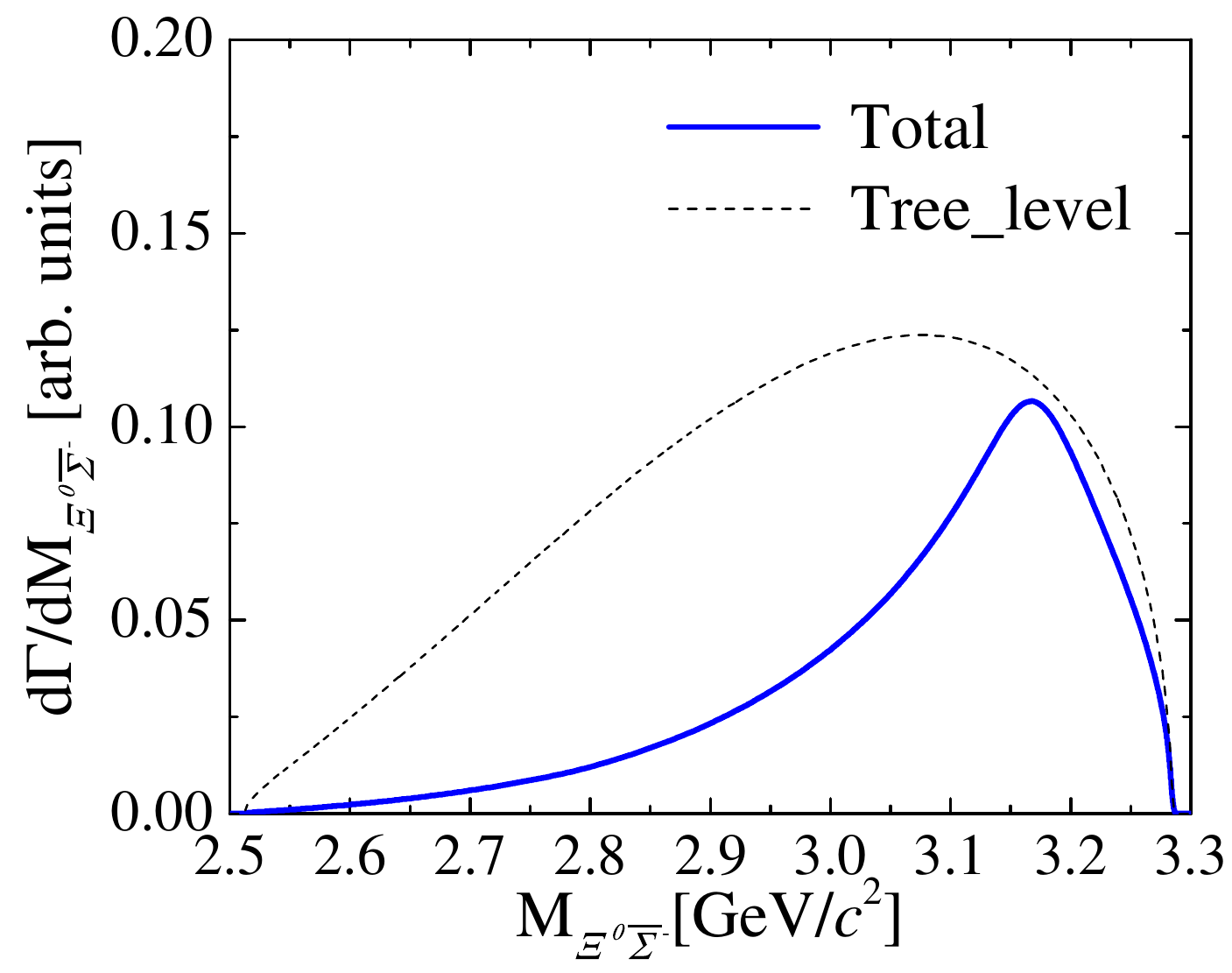}
\caption{
Benchmark invariant-mass distributions for $\psi(3770)\to K^+\Xi^0\bar\Sigma^-$:
$K^+\Xi^0$ (left), $K^+\bar\Sigma^-$ (middle), and
$\Xi^0\bar\Sigma^-$ (right). The solid blue and dashed gray
curves show the full and tree-level results, respectively.
The parameters are $\widetilde A / \widetilde B =2.8$ and
$q_{\rm max}=630\,\mathrm{MeV}$.
The distributions are shown in arbitrary units.
}
\label{fig:kaon}
\end{figure}

{

The $K^+\bar\Sigma^-$ distribution shows a pronounced
near-threshold enhancement associated with the $\Xi(1690)$
in the present calculation. The full curve reaches a maximum
just above threshold and decreases with increasing invariant
mass, while the tree-level contribution varies smoothly.
{The full distribution exceeds the tree-level result
near threshold and falls below it at higher invariant masses.}
This structure arises from the coupled-channel interactions
of $\pi\Xi$, $\bar K\Lambda$, $\bar K\Sigma$, and
$\eta\Xi$. Charge conjugation gives the
$K^+\bar\Sigma^-$ scattering amplitude from the corresponding
$\bar K\Sigma$ amplitude. The threshold and interference
with direct production shape the $\Xi(1690)$ enhancement.

}

The $\Xi^0\bar\Sigma^-$ distribution {exhibits a broad
maximum near $3.17\,\mathrm{GeV}$ and lies below the tree-level
result over the physical mass range.}
This spectrum follows from the projection of the same
three-body amplitude. The broad structure reflects the
meson--baryon dynamics together with the production spin
factors and phase space.

\subsection{The \texorpdfstring{$\pi^-\Xi^0\bar\Xi^+$}{pi- Xi0 anti-Xi+} final state}
\label{sec:pionresults}

{

Both the $\pi^-\Xi^0$ and $\pi^-\bar\Xi^+$ spectra in
Fig.~\ref{fig:pion} contain contributions from the
$\Xi(1620)$ and $\Xi(1690)$. A weaker, broader enhancement
appears in the $\Xi(1620)$ region, while a sharp enhancement near
$1.69\,\mathrm{GeV}$ corresponds to the $\Xi(1690)$.
For $\widetilde A / \widetilde B =2.8$, the $\Xi(1620)$ peak is much smaller than the
$\Xi(1690)$ peak. The tree-level curves vary smoothly across
both resonance regions. In the isospin limit, the two pion
channels involve the same reduced $I=1/2$ scattering
amplitudes, with charge conjugation giving the
meson--antibaryon amplitudes.

The relative strengths of the $\Xi(1620)$ and $\Xi(1690)$
signals depend on the ratio $\widetilde A / \widetilde B$. The $\pi\Xi$,
$\bar K\Lambda$, $\bar K\Sigma$, and $\eta\Xi$
contributions in Eq.~\eqref{eq:Rpi23-isospin} involve
different combinations of $\widetilde A$ and $\widetilde B$. Varying this ratio
changes the channel weights and interference in the decay
amplitude, while the two-body scattering amplitudes remain
fixed. For the choice $\widetilde A / \widetilde B =2.8$, the $\Xi(1690)$ signal
is more pronounced than the $\Xi(1620)$ structure in
Fig.~\ref{fig:pion}.

}

\begin{figure}[H]
\centering
\includegraphics[width=0.3\textwidth]{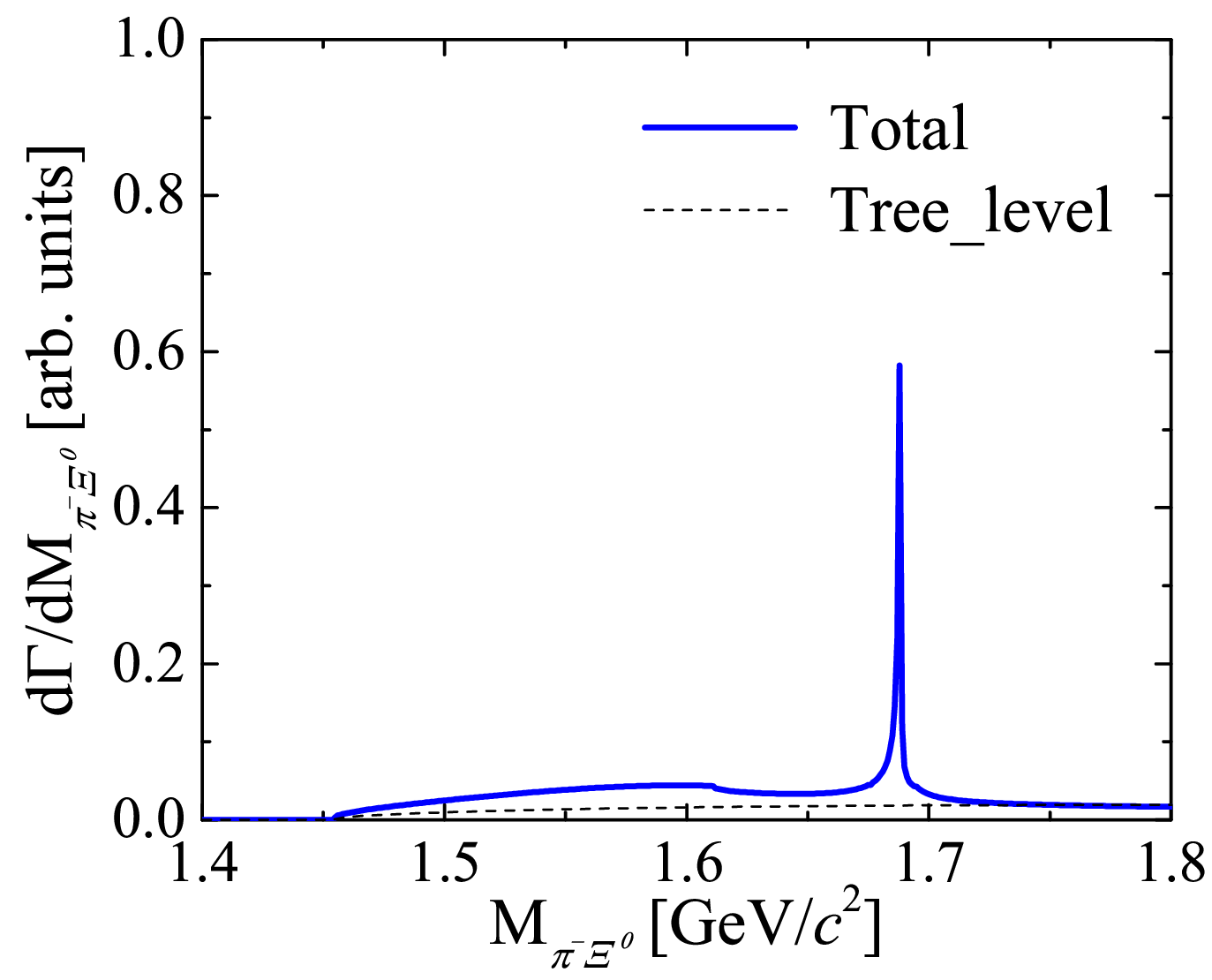}
  \includegraphics[width=0.3\textwidth]{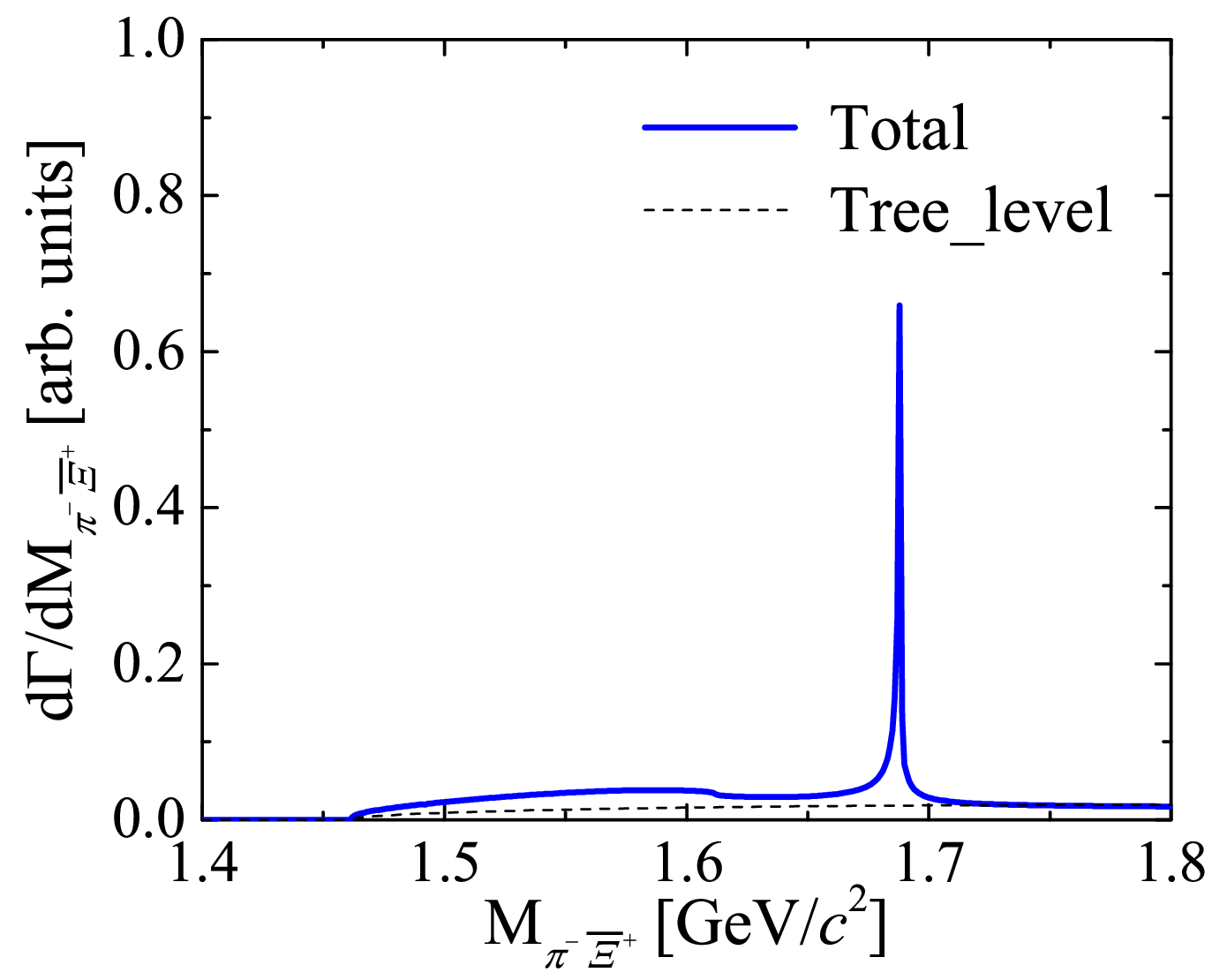}
  \includegraphics[width=0.3\textwidth]{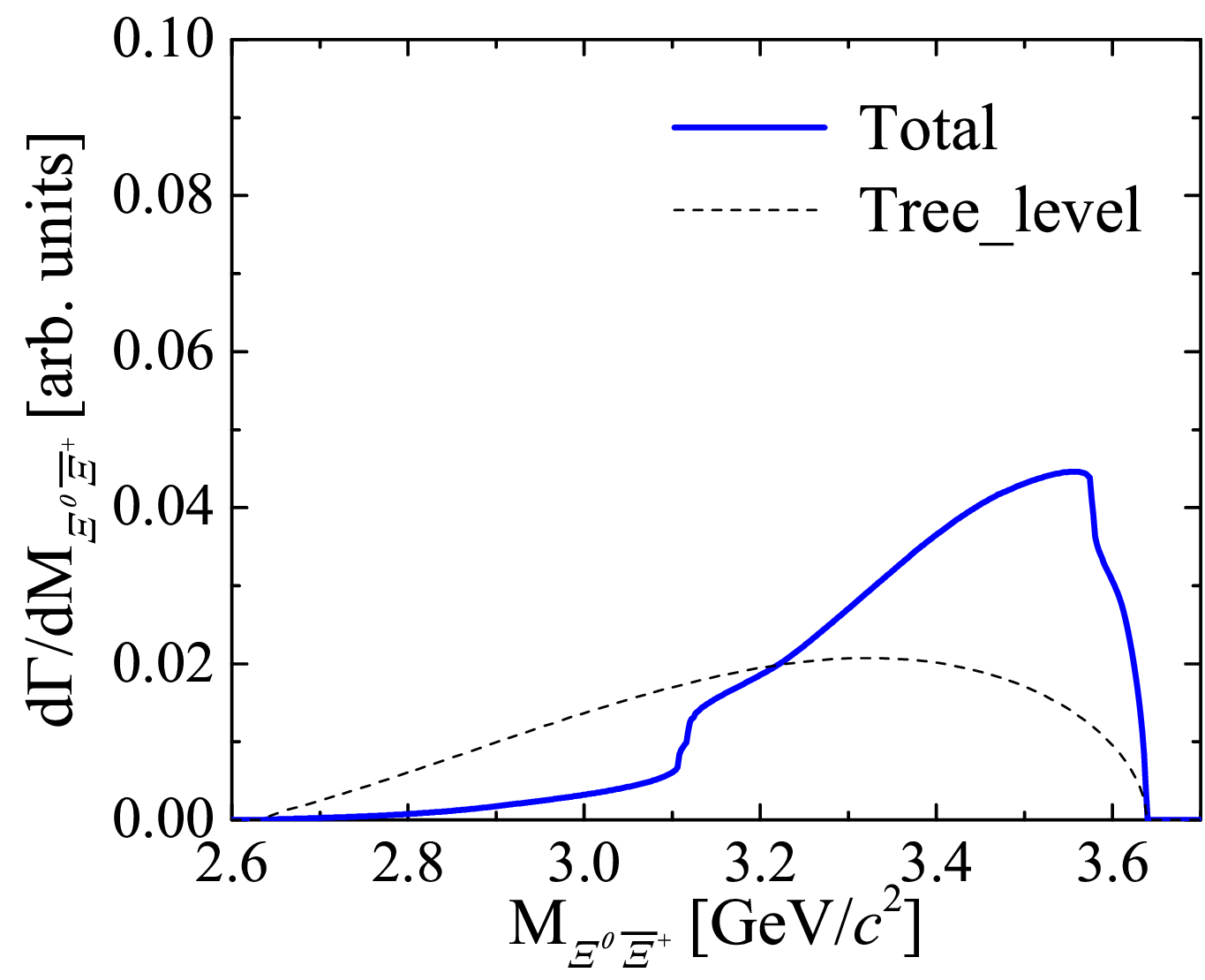}
\caption{
Benchmark invariant-mass distributions for $\psi(3770)\to\pi^-\Xi^0\bar\Xi^+$: $\pi^-\Xi^0$ (left), $\pi^-\bar\Xi^+$ (middle), and $\Xi^0\bar\Xi^+$ (right). The curve convention and stated benchmark parameters are the same as in Fig.~\ref{fig:kaon}. }
\label{fig:pion}
\end{figure}

The $\Xi^0\bar\Xi^+$ spectrum is lower than the tree-level
result at small invariant masses, rises more rapidly near
$3.1\,\mathrm{GeV}$, and develops a broad enhancement around
$3.5$--$3.6\,\mathrm{GeV}$. Within the present model, this
behavior follows from the projection of the meson--baryon
dynamics and the coherent interference in the decay amplitude.

Three-body kinematics gives the mass range of this
reflection. For $M_{\pi^-\Xi^0}=1.69\,\mathrm{GeV}$,
$M_\psi=3.773\,\mathrm{GeV}$, and the particle masses in
Ref.~\cite{ParticleDataGroup:2026mpi}, the corresponding
$\Xi^0\bar\Xi^+$ mass range is approximately
$3.10<M_{\Xi^0\bar\Xi^+}<3.57\,\mathrm{GeV}$.
This interval overlaps the region where the full spectrum
differs most from the tree-level result. The estimate gives
the kinematic range of the reflection, while the strength
follows from the complete decay amplitude.

\subsection{Interpretation and comparison with experiment}
\label{sec:discussion}

{

The $\Xi(1690)$ appears as a near-threshold enhancement
in the $K^+\bar\Sigma^-$ distribution and as a sharp peak
in the two pion spectra. These structures involve the
$\bar K\Sigma$ and $\pi\Xi$ amplitudes of the same
coupled-channel system. 
The $\pi\Xi$ threshold lies below the $\bar K\Sigma$
threshold, while the physical $K^+\bar\Sigma^-$ spectrum
is restricted to invariant masses above the corresponding
two-body threshold.
{In the kaon mode, the $K^+\Xi^0$ and
$\Xi^0\bar\Sigma^-$ distributions are reduced relative to the
tree-level counterparts over most of the allowed mass ranges, while the $K^+\bar\Sigma^-$
distribution retains a pronounced near-threshold enhancement.}
The pion mode also contains a weaker $\Xi(1620)$ structure
for $\widetilde A / \widetilde B =2.8$. The comparison of the two resonance regions
provides information on both the coupled-channel dynamics
and the relative production coefficients. The $\Xi^0\bar\Sigma^-$ and $\Xi^0\bar\Xi^+$ spectra
are obtained by integrating the squared three-body decay
amplitudes over the remaining phase-space variables.
Within the present model, the broad structures reflect
the meson--baryon and meson--antibaryon dynamics, together
with the production spin factors and three-body phase space.

}

The predictions describe the $\psi(3770)$ decay component
of the production process. The BESIII observation of
$\psi(3770)\to K^+\Xi^0\bar\Sigma^-$~\cite{BESIII:2026oyx}
motivates measurements of the pairwise invariant-mass
distributions. A joint analysis of the kaon and pion modes,
including the corresponding Dalitz distributions, provides
a test of the coupled-channel dynamics and the common SU(3)
production weights.

}

{
\section{Conclusions}
\label{sec:conclusions}

We have organized a theoretical description of 
$\psi(3770)\to K^+\Xi^0\bar\Sigma^-$ and
$\psi(3770)\to\pi^-\Xi^0\bar\Xi^+$ using SU(3) flavor
symmetry and the chiral unitary approach. Two SU(3)-invariant
interactions determine the intermediate-channel weights in
terms of the common coefficients $\widetilde A$ and $\widetilde B$. We evaluate
the meson--baryon amplitudes in the $S=-1$, $I=1$ and
$S=-2$, $I=1/2$ sectors and use charge conjugation for the
meson--antibaryon amplitudes. The tree-level and rescattering
contributions are combined coherently with the vector spin
structure to calculate all six two-body invariant-mass
distributions.

For $\widetilde A / \widetilde B =2.8$, the
$K^+\bar\Sigma^-$ spectrum shows a pronounced near-threshold
enhancement associated with the $\Xi(1690)$ in the present
calculation. Both the $\pi^-\Xi^0$ and
$\pi^-\bar\Xi^+$ distributions contain a weaker, broader
$\Xi(1620)$ structure and a sharp $\Xi(1690)$ peak near
$1.69\,\mathrm{GeV}$. These signals arise from the coupled
$\pi\Xi$, $\bar K\Lambda$, $\bar K\Sigma$, and
$\eta\Xi$ interactions. The relative strengths of the two
resonance signals depend on $\widetilde A / \widetilde B$ through the channel
weights and interference in the decay amplitude.

The $K^+\Xi^0$ distribution develops a broad maximum.
{The $K^+\Xi^0$ and $\Xi^0\bar\Sigma^-$ spectra
are reduced relative to the tree-level distributions over
most of the corresponding invariant-mass ranges. The
$\Xi^0\bar\Xi^+$ spectrum is enhanced at higher invariant
masses and suppressed in the low-mass region.}
The $\Xi^0\bar\Sigma^-$ and $\Xi^0\bar\Xi^+$ spectra
follow from projections of the same three-body amplitudes. Within the present model,
these broad structures reflect the meson--baryon dynamics
together with the spin factors and three-body phase space.

The kaon and pion modes provide complementary information
on the $\bar K\Sigma$ and $\pi\Xi$ interactions.
The threshold enhancement, the two pion resonance structures,
and the broad baryon--antibaryon distributions form a set
of correlated predictions with common production coefficients.
Measurements of these spectra at BESIII would test the
final-state interaction mechanism and provide further
information on the dynamics associated with the
$\Xi(1620)$ and $\Xi(1690)$.

}

\section*{Acknowledgments}
We would like to acknowledge the useful discussions and direction from Feng Kun Guo.
One of us, E.O. thanks President’s International Fellowship Initiative (PIFI) of the Chinese Academy of Sciences under Grant No. 2026PD0136 for partial support.
We also would like to thank Dr. Yushan Ren for checking the results of our paper. This work is partly supported by the
National Natural Science Foundation of China (NSFC)
under Grants No. 12405089 and No. 12575082, and by the China Postdoctoral Science Foundation under Grant No. 2022M720360
and No. 2022M720359. J. Song would also like to thank the support from the Hainan Provincial Excellent Talent Team under the “Four Talents” Gathering Program of Hainan Province.
This work is also supported by the Grants PID2023-
147458NB-C21 and CEX2023-001292-S funded by MI-
CIU/AEI/10.13039/501100011033 and by ERDF/EU,
as well as of the PROMETEO program Grant
CIPROM/2023/59 funded by Generalitat Valenciana
10.13039/501100003359.

\bibliography{refs.bib} 
\end{document}